\documentclass[aps,prl,twocolumn,superscriptaddress,amsmath,amssymb,floatfix,nofootinbib]{revtex4-2}

\usepackage[T1]{fontenc}
\usepackage[utf8]{inputenc}
\usepackage{graphicx}
\usepackage{mathtools}
\providecommand*\coloneqq{\vcentcolon\mathrel{\mkern-1.2mu}=}
\usepackage{amsthm}
\usepackage{xcolor}
\usepackage{xr-hyper}
\usepackage[colorlinks=true,linkcolor=blue!50!black,citecolor=blue!50!black,urlcolor=blue!50!black]{hyperref}
\newtheorem{theorem}{Theorem}
\newtheorem{corollary}[theorem]{Corollary}
\newtheorem{proposition}[theorem]{Proposition}

\newcommand{\SIsec}[1]{\textbf{SI} Sec.~\ref*{SI-#1}}

\begin{document}

\title{Fractals and mirrors in evolutionary kaleidoscopes}

\author{David A. Brewster}
\affiliation{John A. Paulson School of Engineering and Applied Sciences, Harvard University, Boston, Massachusetts 02134, USA}
\affiliation{Department of Molecular and Cellular Biology, Harvard University, Cambridge, Massachusetts 02138, USA}
\affiliation{Department of Organismic and Evolutionary Biology, Harvard University, Cambridge, Massachusetts 02138, USA}
\author{Martin A. Nowak}
\affiliation{Department of Organismic and Evolutionary Biology, Harvard University, Cambridge, Massachusetts 02138, USA}
\affiliation{Department of Mathematics, Harvard University, Cambridge, Massachusetts 02138, USA}

\begin{abstract}
In a spatial prisoner's dilemma on a 2D grid, one defector among cooperators grows into symmetric patterns.
First, we prove the expanding front converges to the Sierpi\'nski triangle in 2D and to a self-similar fractal in
higher dimensions when the payoffs are tuned appropriately.
Other lattices also have fractal fronts.
Secondly, for every arrangement of mirrors through a common point in any dimension, we prove the game reduces to
one chamber.
Each symmetric pattern is a kaleidoscope in the Coxeter sense.
Finally, we prove approximate kaleidoscopes persist in stochastic evolutionary dynamics.
\end{abstract}

\maketitle

Intricate patterns in space and time arise from simple deterministic rules in cellular automata and in systems
far from equilibrium~\cite{wolfram1983,cross1993}.
Games between neighbors on a graph are rules of the same kind, with individuals in place of cells.
Because individuals interact only with neighbors, cooperators can form clusters and persist among
defectors~\cite{nowak2006five,lindgren1994,hauert2002,lieberman2005,santos2005,ohtsuki2006nature,szabo2007,perc2017,allen2017,kolotev2018,burovski2019}.
In 1992, Nowak and May introduced a deterministic model of spatial cooperation with simultaneous updating of all
individuals~\cite{nowakmay1992}.
On a square lattice, one defector among cooperators grows into a sequence of symmetric patterns.

The symmetric patterns have two prominent features.
Firstly, at every generation equal to a power of two the boundary of the pattern is an unbroken square of defectors,
although the squares were described without a proof~\cite{nowakmay1992,nowakmay1993}.
Secondly, at every generation the pattern also has the mirror symmetries of the square, because the update rule is
symmetric~\cite{nowakmay1992}.
Here we prove both of these observations and generalize the results to higher dimensions and stochastic updating rules.

Individuals occupy the vertices of a graph $G$.
The population size $N$ is the number of individuals.
Each individual is a cooperator ($C$) or a defector ($D$).
Each individual plays the prisoner's dilemma once with every neighbor.
A cooperating neighbor pays $1$ to a cooperator and pays $b>1$ to a defector.
A defecting neighbor pays $0$.
Each individual also plays one game with itself, with weight $w\ge0$.
A cooperator with $k$ cooperating neighbors earns $w+k$.
A defector with $k$ cooperating neighbors earns $bk$.
The original model uses $w=1$~\cite{nowakmay1992,nowakmay1993}.

In every generation, all individuals update at the same time.
The dynamics are different for other update orders~\cite{huberman1993,nbm1994pnas}.
The neighborhood of an individual consists of the individual and the neighbors of the individual.
Each individual adopts the strategy of the highest earner in the neighborhood of the individual.
We write $s_t(x)\in\{C,D\}$ for the strategy of individual $x$ in generation $t$.
A state is without ties if no neighborhood has a cooperator and a defector tied for the highest payoff.
We study only states without ties.

Let $\mathbb{Z}^2$ be the set of points $(x,y)$ of the plane with integer coordinates $x$ and $y$.
The square lattice is the graph $G$ with one individual at every point of $\mathbb{Z}^2$.
Two individuals at distinct points $(x,y)\ne(x',y')$ are neighbors if $|x-x'|\le1$ and $|y-y'|\le1$.
Each individual therefore has eight neighbors.
The initial state has one defector at the origin $(0,0)$ and cooperators elsewhere.
On the square lattice with $w=1$, every state is without ties for $1.8<b<2$ (Supplementary Information, \textbf{SI}, Sec.~\ref*{SI-si:model}).
For any time $t$, we are on an $n\times n$ board.
For $w=1$, $1.8<b<2$, and every generation $t\le(n-3)/2$, each individual on the board has the same strategy as the
individual at the same point of $\mathbb{Z}^2$ (\SIsec{si:lean}).

An individual switches to $D$ only when a defector is in the neighborhood of the individual.
All defectors of generation $t$ are therefore in the square $[-t,t]^2$.
We call the top row $y=t$ of the square the outer row.
Every statement below about the top row holds for the other three sides of the square after rotation by a multiple of $\pi/2$.

\begin{figure}[t]
\centering
\includegraphics[width=\columnwidth]{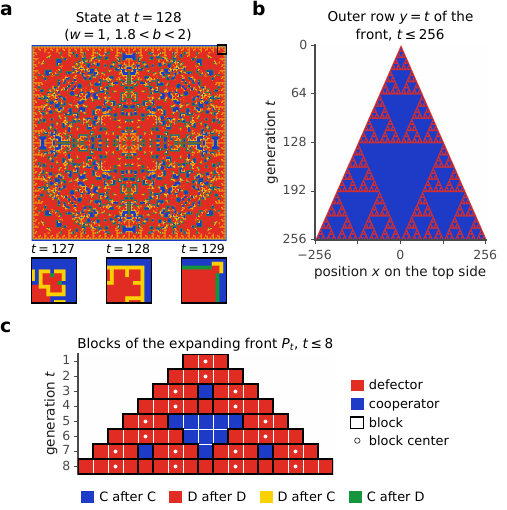}
\caption{The expanding front is Pascal's triangle modulo two.
(a)~The pattern grown from one defector on $\mathbb{Z}^2$ is displayed at generation $t=128$, for $w=1$ and
$1.8<b<2$.
The four colors are the four pairs of strategies of a site in generations $t-1$ and $t$.
The three insets display the boxed corner at $t=127$, $128$, and $129$.
(b)~The outer row $y=t$ is displayed for $t\le256$, with defectors in red, cooperators in blue, and sites outside
the square $[-t,t]^2$ in white.
The outer row equals $P_t$ (Theorem~\ref{thm:front}).
(c)~The outer row is displayed for $t\le8$, with each block of $P_t$ outlined in black.
White dots are the block centers $2(2j-m)$ for $j\in S_m$.
At $t=4$ and $t=8$, neighboring blocks have one common site.}
\label{fig:front}
\end{figure}

Let $S_m\coloneqq\{j:\binom{m}{j}\text{ is odd}\}$ be the set of positions of the odd entries in row $m$ of Pascal's
triangle.
For a generation $t\ge1$, let $m\coloneqq\lfloor(t-1)/2\rfloor$.
Let $r_t\coloneqq1$ for odd $t$ and $r_t\coloneqq2$ for even $t$.
We call the set
\begin{equation}
  P_t\coloneqq\bigcup_{j\in S_m}\bigl\{x\in\mathbb{Z}:\ |x-2(2j-m)|\le r_t\bigr\}
  \label{eq:pascal}
\end{equation}
the expanding front of generation $t$.
The expanding front has one block for every odd entry of row $m$, of three sites at odd $t$ and of five sites at
even $t$ (Fig.~\ref{fig:front}c).

Now we consider higher dimensions.
On the lattice $\mathbb{Z}^d$ with $d\ge2$, two individuals at distinct points $z\ne z'$ are neighbors if
$|z_i-z'_i|\le1$ for every coordinate $i$.
Each individual has $3^d-1$ neighbors.
We write a point of $\mathbb{Z}^d$ as $(u,h)$ with $u\in\mathbb{Z}^{d-1}$ and $h\in\mathbb{Z}$.
We call the set of points with the same $h$ a level.
Let $P_t^{d-1}$ be the set of points of $\mathbb{Z}^{d-1}$ with every coordinate in $P_t$.

\begin{theorem}[The expanding front is Pascal's triangle modulo two in every dimension]\label{thm:front}
Let $d\ge2$, $w>0$, $(3^d-2^d)\,b>w+3^d-1$, and $(3^d-3\cdot2^{d-1})\,b<w+3^d-1-3\cdot2^{d-2}$.
Let every state be without ties.
Start from one defector at the origin of $\mathbb{Z}^d$.
For every $t\ge1$ and every $u\in\mathbb{Z}^{d-1}$,
\[
  s_t((u,t))=D\iff s_t((u,t-1))=D\iff u\in P_t^{d-1} .
\]
\end{theorem}

For $d=2$ and $w=1$, the two conditions are $1.8<b<2$ (Fig.~\ref{fig:front}).
The key step of the proof is a shielding property (\SIsec{si:front}).
While $s_t((u,t))=s_t((u,t-1))$ for every $u$, the levels $h=t+1$ and $h=t$ of the next state do not depend on the
levels $h\le t-2$.
The two outer levels are therefore independent of the irregular interior.
By Pascal's rule, $j\in S_{m+1}$ exactly when one and only one of $j$ and $j-1$ is in $S_m$.
Although the update rule is not additive, the blocks of the level $h=t$ have the space-time pattern of an additive
cellular automaton~\cite{wolfram1983,martin1984,gravner2009,gravner2011}.

The interval of $b$ in Theorem~\ref{thm:front} is sharp.
For every $b$ outside the closed interval without ties, Theorem~\ref{thm:front} is false at a generation $t\le3$.
The interval is nonempty if and only if $2w>3^d-3\cdot2^d+2$.
For $w=1$ and $d\ge3$, the interval is empty.
In exact computations with $w=1$ on $\mathbb{Z}^3$~\cite{moskalenko2021} and $\mathbb{Z}^4$, $s_t((u,t))=D$ exactly when $u\in P_t^{d-1}$,
for an interval of $b$ (\SIsec{si:front}).
At odd $t$, the level $h=t-1$ has more defectors than the level $h=t$.

By Theorem~\ref{thm:front} and Lucas' theorem~\cite{lucas1878}, every individual on the boundary of $[-t,t]^d$
is a defector exactly at the generations $t=2^k$ (Fig.~\ref{fig:front}a, \SIsec{si:front}).

Pascal's triangle modulo two is self-similar.
For $m<2^k$, the set of odd positions in row $2^k+m$ is $S_m\cup(S_m+2^k)$~\cite{lucas1878}.
After rescaling, Pascal's triangle modulo two therefore converges to the Sierpi\'nski triangle, a fractal of Hausdorff
dimension $\log3/\log2$~\cite{hutchinson1981,moran1946,peitgen1992}.
By Theorem~\ref{thm:front}, the space-time trace of the outer row has the same limit (Fig.~\ref{fig:front}b).
For every $d\ge2$, the space-time trace of the level $h=t$ converges to a self-similar fractal of Hausdorff dimension
$\log(2^{d-1}+1)/\log2$ (\SIsec{si:front}).
Fronts with the same self-similar structure appear on other lattices in two, three, and four dimensions for
other intervals of $b$ in exact computations (\SIsec{si:front} and Fig.~\ref*{SI-si:fig:fractals}).

A symmetry of a graph $G$ is a permutation $\phi$ of the vertices of $G$.
Two vertices $\phi x$ and $\phi y$ are neighbors in $G$ exactly when $x$ and $y$ are neighbors in $G$.
The image of a state $s$ under $\phi$ is the state $\phi s$ with $(\phi s)(\phi x)\coloneqq s(x)$.
Let $\Gamma$ be a group of symmetries.
A state $s$ is $\Gamma$-symmetric if $\phi s=s$ for every $\phi\in\Gamma$.
The orbit of an individual $x$ is the set $\Gamma x\coloneqq\{\phi x:\phi\in\Gamma\}$.
In a $\Gamma$-symmetric state, all individuals of an orbit have the same strategy.

Let the individuals of $G$ sit at distinct points of $\mathbb{R}^d$.
We call a hyperplane of $\mathbb{R}^d$ a mirror of $G$ if the reflection in the hyperplane is a symmetry of $G$.
A Coxeter group is a group with a finite set of generators $\sigma_i$ and the defining relations $\sigma_i^2=1$
and $(\sigma_i\sigma_j)^{\ell_{ij}}=1$ for $i\ne j$~\cite{coxeter1973,humphreys1990}.
Here each $\ell_{ij}\ge2$ is an integer or $\infty$.
The finite Coxeter groups are the finite groups generated by reflections of a space $\mathbb{R}^d$.
In a realization of a finite Coxeter group, each generator $\sigma_i$ is the reflection in a mirror.
The mirrors of $\sigma_i$ and $\sigma_j$ meet at the angle $\pi/\ell_{ij}$.
Let $\Gamma$ be a finite Coxeter group generated by reflections in mirrors of $G$.
The mirrors of all reflections in $\Gamma$ have one common point, the center.
The space $\mathbb{R}^d$ is divided by the mirrors into $|\Gamma|$ congruent closed cones called chambers.
Each wall of a chamber is a part of a mirror.
Let $\mathcal{C}$ be a chamber.
Every orbit of $\Gamma$ has exactly one individual in $\mathcal{C}$~\cite[Sec.~1.12]{humphreys1990}.
For an individual $z$, let $\rho(z)$ be the individual of $\mathcal{C}$ in the orbit of $z$.
The chamber game is a game on the individuals of $\mathcal{C}$.
Let $x\in\mathcal{C}$ have the neighbors $z_1,\dots,z_k$ in $G$.
In the chamber game, the individual $x$ has the opponents $\rho(z_1),\dots,\rho(z_k)$, counted with repetition~\cite{sorrentino2019}.
The chamber game has the payoffs and the update rule of the previously defined model, with opponents in place of neighbors.
For a state $s$ of the chamber game, let $M_{\mathcal{C}}(s)$ be the next state.
We write $s|_{\mathcal{C}}$ for the restriction of a state $s$ to $\mathcal{C}$.

\begin{proposition}[On symmetric states, the game is the chamber game]\label{thm:game}
Let $s_t$ be a $\Gamma$-symmetric state without ties.
Then $s_{t+1}$ is $\Gamma$-symmetric with $s_{t+1}|_{\mathcal{C}}=M_{\mathcal{C}}(s_t|_{\mathcal{C}})$.
\end{proposition}

By induction, every later state is $\Gamma$-symmetric if every state is without ties.
Proposition~\ref{thm:game} is the restriction of an equivariant map to a fixed-point subspace~\cite{golubitsky2002}.
Let a neighbor $z$ of an individual $x\in\mathcal{C}$ be in the chamber across one wall of $\mathcal{C}$.
Then $\rho(z)$ is the mirror image of $z$ in the wall (\SIsec{si:orbits}).
Each wall is therefore a reflecting wall.
The whole pattern is the chamber repeated by the reflections of $\Gamma$.
Every $\Gamma$-symmetric pattern is therefore a kaleidoscope in the Coxeter sense~\cite{coxeter1973}.

\begin{figure}[t]
\centering
\includegraphics[width=\columnwidth]{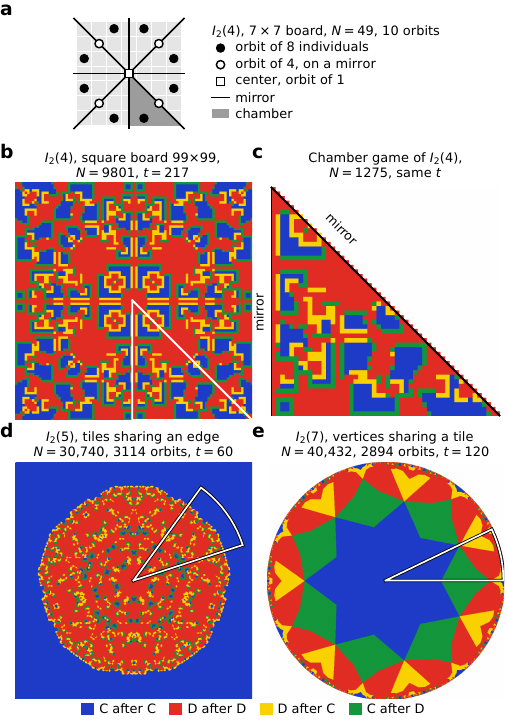}
\caption{Symmetric patterns are kaleidoscopes in the Coxeter sense.
(a)~The four mirrors of the group $I_2(4)$, one chamber, and three orbits are displayed on a $7\times7$ board.
The colors of panels b to e are the colors of Fig.~\ref{fig:front}a.
(b)~The kaleidoscope on the $99\times99$ board ($N=9801$) is displayed at $t=217$, for $w=1$, $b=1.85$, and one
defector at the center~\cite{nowakmay1992,wu2023}.
(c)~The chamber game with $N=1275$ has the same state in the chamber (Proposition~\ref{thm:game}).
The diagonal and the vertical mirror are reflecting walls.
(d)~A kaleidoscope with the group $I_2(5)$ is displayed at $t=60$, for $w=3$ and $3.5<b<4$.
The individuals are the tiles, with tiles sharing an edge as neighbors.
In the initial state, the $90$ tiles within five neighbor spacings of the center are defectors.
(e)~A kaleidoscope with the group $I_2(7)$ on a disc of the hyperbolic tiling by heptagons is displayed in the
Poincar\'e disk model at $t=120$, for $w=5$ and $2.25<b<2.\overline{285714}$.
The individuals are the vertices, with vertices of a common tile as neighbors.
In the initial state, the $7$ corners of the central heptagon are defectors.
In panels b, d, and e, one chamber is outlined in white.}
\label{fig:mirrors}
\end{figure}

In the plane, the dihedral group $I_2(p)$ of order $2p$ is the Coxeter group with two generators and $\ell_{12}=p$.
The group $I_2(p)$ is generated by the reflections in two mirrors at the angle $\pi/p$ with $p\ge2$.
For $p\ge3$, the group $I_2(p)$ is the symmetry group of a regular $p$-gon.
A chamber of $I_2(p)$ is a wedge of angle $\pi/p$ between two mirrors.
On the square lattice, the vertical axis and the diagonal through the origin are mirrors at the angle $\pi/4$
(Fig.~\ref{fig:mirrors}a).
A single defector at the origin is $I_2(4)$-symmetric (Fig.~\ref{fig:mirrors}b,c).
On an $n\times n$ board with odd $n$, the wedge has $(n+1)(n+3)/8$ of the $N=n^2$ individuals (\SIsec{si:wedge}).

A lattice in the plane has the group $I_2(p)$ only for $p\in\{2,3,4,6\}$~\cite{grunbaum1987}.
The group $I_2(5)$ is the group of a patch of a Penrose tiling around the center of fivefold
symmetry (Fig.~\ref{fig:mirrors}d)~\cite{penrose1974,penrose1979}.
The group $I_2(7)$ is the group of a disc of the hyperbolic plane tiled by regular heptagons, three at every
vertex (Fig.~\ref{fig:mirrors}e)~\cite{beardon1983}.

\begin{figure*}[t]
\centering
\includegraphics[width=\textwidth]{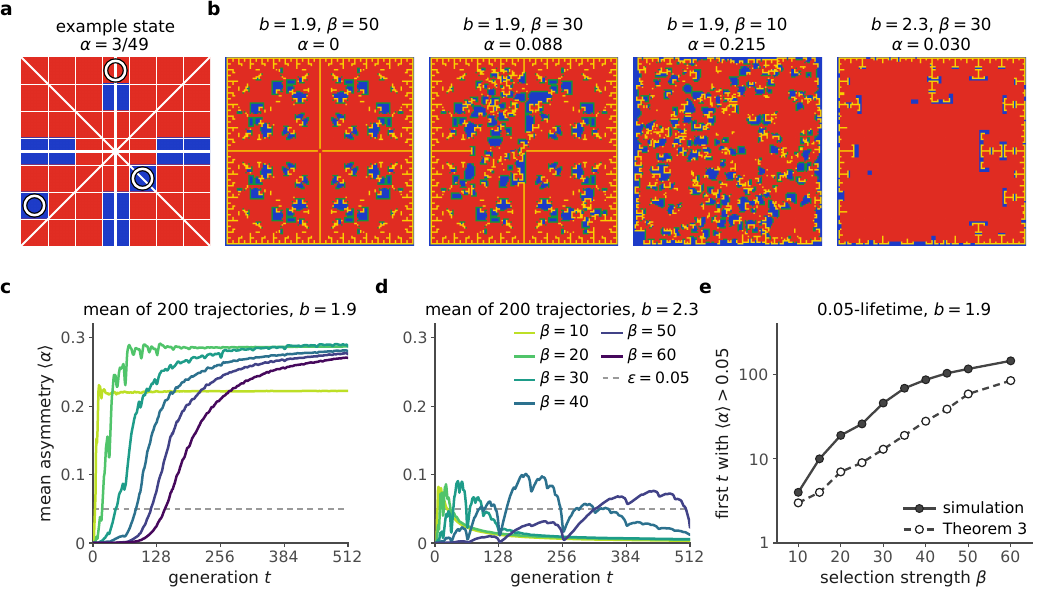}
\caption{Kaleidoscopes with stochasticity on the square lattice, for $w=1$ and one defector at the origin in the initial
state.
(a)~The asymmetry is displayed for an example, with defectors in red and cooperators in blue.
The state is the state $s_3$ of the deterministic trajectory for $b=1.9$ after a change of the strategies of the
three circled individuals.
White lines are the four mirrors of $I_2(4)$.
The asymmetry of the example is $\alpha=3/49$.
(b)~Four trajectories are displayed at $t=64$, each with the asymmetry $\alpha$ of the displayed state.
The colors are the colors of Fig.~\ref{fig:front}a.
(c)~The mean asymmetry $\langle\alpha\rangle$ of $200$ simulated trajectories is displayed against the generation
for $b=1.9$ and six values of $\beta$.
For each $\beta$, the mean asymmetry remains near zero for a number of generations and then increases to a value
between $0.22$ and $0.30$.
The dashed line is at $\langle\alpha\rangle=0.05$.
(d)~The same mean is displayed for $b=2.3$ and five values of $\beta$.
The mean asymmetry remains below $0.11$.
(e)~The first generation with a mean asymmetry above $0.05$ is displayed against $\beta$ for $b=1.9$.
Filled circles are the $200$ simulated trajectories.
Open circles are the bound of Theorem~\ref{thm:det}.}
\label{fig:noise}
\end{figure*}

Evolutionary games on graphs are often considered with stochastic update rules~\cite{lieberman2005,szabo2007}.
Let $\pi_s(y)$ be the payoff of an individual $y$ in a state $s$.
Let $\beta>0$ be the selection strength.
In the stochastic rule, each individual $x$ independently chooses one individual $y$ of the neighborhood of $x$
with probability proportional to $e^{\beta\pi_s(y)}$ and adopts the strategy of $y$.
In a state without ties, the limit $\beta\to\infty$ is the deterministic rule.
We write $s^\beta_t$ for the state of generation $t$ of the stochastic rule, with $s^\beta_0=s_0$.

Let $s_0$ be $\Gamma$-symmetric with finitely many defectors.
A trajectory is one sequence of states $s^\beta_0,s^\beta_1,s^\beta_2,\dots$ of the stochastic rule.
For every $t$, every state $s$, and every $\phi\in\Gamma$, the states $s$ and $\phi s$ have the same probability in
generation $t$ (\SIsec{si:noise}).
The states of one trajectory are not $\Gamma$-symmetric in general.
We measure the distance of a state from the $\Gamma$-symmetric states.
Let $R_t$ be the set of individuals at graph distance at most $t$ from a defector of $s_0$.
For an orbit $O$ of $\Gamma$, let $\kappa_O(s)$ be the number of cooperators of $O$ in a state $s$.
The asymmetry of a state $s$ of generation $t$ is the sum over the orbits in $R_t$
\begin{equation}
  \alpha(s)\coloneqq\frac{1}{|R_t|}\sum_{O\subseteq R_t}\min\bigl\{\kappa_O(s),\,|O|-\kappa_O(s)\bigr\}.
  \label{eq:asym}
\end{equation}
The asymmetry is the smallest fraction of the individuals of $R_t$ who must change strategy to reach a
$\Gamma$-symmetric state (Fig.~\ref{fig:noise}a).
A kaleidoscope has asymmetry $0$.
For $\varepsilon\ge0$, we call a state $s$ with $\alpha(s)\le\varepsilon$ an $\varepsilon$-approximate kaleidoscope.

Let $\langle\alpha(s^\beta_t)\rangle$ be the mean of the asymmetry over the trajectories.
For $u\ge0$, let $\mu_u$ be the expected number of individuals $x$ who adopt a strategy different from
$s_{u+1}(x)$ in one generation of the stochastic rule from the state $s_u$ of the deterministic trajectory.

\begin{theorem}[The mean asymmetry is bounded by a sum over the deterministic trajectory]\label{thm:det}
Let every state of the deterministic trajectory be without ties.
Let every individual have at most $V(r)$ individuals at graph distance at most $r$.
For every $\beta>0$ and every $t\ge1$,
\[
  \langle\alpha(s^\beta_t)\rangle\le\frac{1}{|R_t|}\sum_{u=0}^{t-1}\mu_u\,V\bigl(2(t-1-u)\bigr).
\]
\end{theorem}

Let every individual have at most $\Delta$ neighbors.
Let $\delta$ be the smallest value of $|w+i-bj|$ over the integers $0\le i\le\Delta$ and $0\le j\le\Delta$.
If $\delta>0$, then every state is without ties.
In every state, every individual adopts the strategy other than the strategy of the deterministic rule with
probability at most $\Delta e^{-\beta\delta}$.
Hence $\mu_u\le|R_t|\,\Delta e^{-\beta\delta}$ for every $u<t$ (\SIsec{si:noise}).

\begin{corollary}[The mean asymmetry is small for long times]\label{thm:bound}
Let every individual have at most $V(r)$ individuals at graph distance at most $r$.
Let $\delta>0$.
For every $\beta>0$ and every $t\ge1$,
\[
  \langle\alpha(s^\beta_t)\rangle\le\Delta\,e^{-\beta\delta}\sum_{u=0}^{t-1}V(2u).
\]
\end{corollary}

The first state of every trajectory is the kaleidoscope $s_0$.
We call the first generation $t$ with $\langle\alpha(s^\beta_t)\rangle>\varepsilon$ the $\varepsilon$-lifetime.
For every $c>1$ and every generation $t$ before the $\varepsilon$-lifetime, the state $s^\beta_t$ is a
$c\varepsilon$-approximate kaleidoscope with probability at least $1-1/c$ by Markov's inequality.
On the square lattice, the right side of Corollary~\ref{thm:bound} is at most $(128/3)\,t^3e^{-\beta\delta}$.
The $\varepsilon$-lifetime is therefore above $(3\varepsilon e^{\beta\delta}/128)^{1/3}$.
The $\varepsilon$-lifetime increases at least exponentially with the selection strength.
On the square lattice with $b=1.9$, the right side of Theorem~\ref{thm:det} and the simulated mean asymmetry
first exceed the threshold of Fig.~\ref{fig:noise}e at generations of the same order of magnitude.
After the $\varepsilon$-lifetime, the states of a trajectory are irregular (Fig.~\ref{fig:noise}b,c).
For $b=2.3$, defectors occupy most of $R_t$.
The mean asymmetry remains small (Fig.~\ref{fig:noise}b,d).

The patterns of the deterministic spatial prisoner's dilemma have two exact structures, a fractal front and a
chamber repeated by mirrors.
The mirror structure depends only on the invariance of the update rule under the symmetries of the graph.
With stochasticity, the mirror symmetry holds only for the distribution of the states.
Proofs of the fractal on the other lattices and on $\mathbb{Z}^d$ with $w=1$ and $d\ge3$,
a description of the irregular interior of the growing square,
and a sharp estimate of the $\varepsilon$-lifetime are open problems.
With the Lean proof assistant and the Mathlib library~\cite{demoura2021lean4,mathlib2020}, we checked
Theorem~\ref{thm:front} for $d=2$, Proposition~\ref{thm:game}, and, on finite graphs, Theorem~\ref{thm:det}
and Corollary~\ref{thm:bound} (\SIsec{si:lean}).

\begin{acknowledgments}
\textit{AI Statement.} We used Claude Fable 5.2 (Anthropic) to draft proofs, Lean code, text, and the code for the figures.
We checked and revised all output and take full responsibility for the content.
Some computations were run on the FASRC Cannon cluster supported by the FAS Division of Science Research Computing
Group at Harvard University.
\end{acknowledgments}

\textit{Data availability.} All code and data are openly available at \url{https://github.com/davidb2/kaleidoscopes} (release v1.0.0).

\bibliography{sources}

\end{document}


\title{Supplementary Information for ``Fractals and mirrors in evolutionary kaleidoscopes''}
\author{David A. Brewster}
\affiliation{John A. Paulson School of Engineering and Applied Sciences, Harvard University, Boston, Massachusetts 02134, USA}
\affiliation{Department of Molecular and Cellular Biology, Harvard University, Cambridge, Massachusetts 02138, USA}
\affiliation{Department of Organismic and Evolutionary Biology, Harvard University, Cambridge, Massachusetts 02138, USA}
\author{Martin A. Nowak}
\affiliation{Department of Organismic and Evolutionary Biology, Harvard University, Cambridge, Massachusetts 02138, USA}
\affiliation{Department of Mathematics, Harvard University, Cambridge, Massachusetts 02138, USA}
\maketitle

\section{The model and the absence of ties}
\label{si:model}

Individuals occupy the vertices of a locally finite graph $G$ with vertex set $V$.
We write $\Nb(x)$ for the set of neighbors of an individual $x$.
The closed neighborhood of $x$ is $\Nb[x]\coloneqq \Nb(x)\cup\{x\}$.
A state is a map $s:V\to\{C,D\}$.
The number of cooperating neighbors of $x$ in state $s$ is $k_s(x)\coloneqq|\{y\in \Nb(x):s(y)=C\}|$.
The payoff of $x$ in state $s$ is $\pi_s(x)\coloneqq w+k_s(x)$ if $s(x)=C$ and $\pi_s(x)\coloneqq b\,k_s(x)$ if $s(x)=D$.
We call $M$ the update map.
In the next state $M(s)$, individual $x$ adopts the strategy of an individual with the highest payoff in $\Nb[x]$.
The state of generation $t+1$ is $s_{t+1}=M(s_t)$.
State $s$ has a tie at $x$ if a cooperator and a defector in $\Nb[x]$ have the same highest payoff in $\Nb[x]$.
State $s$ is without ties if $s$ has a tie at no individual.

Let $\Delta$ be the largest number of neighbors of an individual of $G$.
A tie between a cooperator and a defector requires $w+i=bj$ for some integers $0\le i\le\Delta$ and
$0\le j\le\Delta$.
We call the lines $w+i=bj$ with $j\ge1$ in the $(w,b)$ plane the comparison lines.
For fixed $w$, the comparison values are the values of $b$ on comparison lines.
Each endpoint of an interval of $b$ is exact, with an overline on repeating digits, or rounded inward.
For $w>0$ and $(w,b)$ on no comparison line, every state is without ties.
On the $n\times n$ board, only individuals on the board take part in payoffs and imitation.

\begin{lemma}[No ties on the square lattice at $w=1$]\label{si:lem:noties}
Let $G=\mathbb{Z}^2$ with eight neighbors, $w=1$, and $1.8<b<2$.
Then every state is without ties.
Let $x$ be a cooperator and $y$ a defector in a state $s$.
The sign of $\pi_s(x)-\pi_s(y)$ is the same for every $b$ with $1.8<b<2$.
\end{lemma}

\begin{proof}
A cooperator payoff is an integer $1+i$ with $0\le i\le8$.
A defector payoff $bj$ with $1\le j\le5$ is in one of the open intervals $(1.8,2)$, $(3.6,4)$, $(5.4,6)$, $(7.2,8)$,
and $(9,10)$.
No integer is in one of the five intervals.
A defector payoff $bj$ with $j\ge6$ exceeds $9$.
The defector payoff $0$ is below $1$.
\end{proof}

\section{The expanding front is Pascal's triangle modulo two}
\label{si:front}

We prove Theorem~\MT{thm:front} on the lattice $\mathbb{Z}^d$ with $3^d-1$ neighbors for every $d\ge2$.
The closed neighborhood of $z\in\mathbb{Z}^d$ is $\Nb[z]\coloneqq z+\{-1,0,1\}^d$.
Every individual has $\Delta=3^d-1$ neighbors.
We write a point of $\mathbb{Z}^d$ as $(u,h)$ with $u\in\mathbb{Z}^{d-1}$ and the height $h\in\mathbb{Z}$.
We call the set of points with height $h$ the level $h$.
We identify level $h$ with the set of points $u\in\mathbb{Z}^{d-1}$ with a defector at $(u,h)$.
For $u\in\mathbb{Z}^{d-1}$, the box around $u$ is $\Omega(u)\coloneqq u+\{-1,0,1\}^{d-1}$.
The closed neighborhood of $(u,h)$ is the set of points $(v,h')$ with $v\in\Omega(u)$ and $|h'-h|\le1$.

For integers $a\le c$ we write $[a,c]\coloneqq\{a,a+1,\dots,c\}$.

An end of a set $P\subseteq\mathbb{Z}$ is a point $x\in P$ with $x-1\notin P$ or $x+1\notin P$.
The edge map is $L(P)\coloneqq\{x\in\mathbb{Z}:|x-e|\le1\text{ for some end }e\text{ of }P\}$.
The expanding fronts $P_t$ are defined in Eq.~(\MT{eq:pascal}) of the main text.

\begin{lemma}[The image of each expanding front under the edge map is the next expanding front]\label{si:lem:block}
For every $t\ge1$, $L(P_t)=P_{t+1}$.
\end{lemma}

\begin{proof}
Fix $m\ge0$ and let $c_j\coloneqq4j-2m$ be the center of the block of index $j$.
For $t=2m+1$, the set $P_{2m+1}$ is the union of the blocks $[c_j-1,c_j+1]$ over $j\in S_m$.
The distance between two distinct centers is at least $4$.
Two blocks are therefore separated by a gap of at least one site.
The ends of $P_{2m+1}$ are exactly the points $c_j\pm1$.
Hence $L(P_{2m+1})=\bigcup_{j\in S_m}[c_j-2,c_j+2]=P_{2m+2}$.

For $t=2m+2$, the set $P_{2m+2}$ is the union of the blocks $[c_j-2,c_j+2]$ over $j\in S_m$.
Blocks of consecutive indices have exactly one common site, because $c_j+2=c_{j+1}-2$.
We split $S_m$ into maximal segments $\{p,p+1,\dots,q\}$ of consecutive integers.
The union of the blocks of a segment is the interval $[c_p-2,c_q+2]$ of at least five sites.
If the next segment has the first element $p'$, then $p'\ge q+2$ and $c_{p'}-2\ge c_q+6$.
Distinct segments are therefore separated by at least three sites.
The ends of $P_{2m+2}$ are exactly the points $c_p-2$ and $c_q+2$ of the segments.
Hence $L(P_{2m+2})$ is the union of the sets $[c_p-3,c_p-1]\cup[c_q+1,c_q+3]$ over the segments $\{p,\dots,q\}$.
With $c'_j\coloneqq4j-2(m+1)=c_j-2$, the union is the union of the blocks $[c'_j-1,c'_j+1]$ over the set
$S'\coloneqq\{p: p\text{ is the first element of a segment}\}\cup\{q+1: q\text{ is the last element of a segment}\}$.
By Pascal's rule, $\binom{m+1}{j}\equiv\binom{m}{j}+\binom{m}{j-1}\pmod 2$.
So $j\in S_{m+1}$ exactly when one and only one of $j$ and $j-1$ is in $S_m$.
Equivalently, $j\in S_{m+1}$ exactly when $j$ is the first element of a segment or $j-1$ is the last element of a
segment.
Hence $S'=S_{m+1}$ and $L(P_{2m+2})=P_{2m+3}$.
\end{proof}

For a set $P\subseteq\mathbb{Z}$, the set $P^{d-1}\subseteq\mathbb{Z}^{d-1}$ is the set of points with every
coordinate in $P$.
A maximal interval of $P$ is a set $[a,c]\subseteq P$ with $a-1\notin P$ and $c+1\notin P$.
We write $\partial P$ for the set of ends of $P$.
A corner of $P^{d-1}$ is a point of $(\partial P)^{d-1}$.
Every maximal interval of an expanding front $P_t$ has at least three points (proof of
Lemma~\ref{si:lem:block}).
We call the two inequalities
\begin{equation}
  (3^d-2^d)\,b>w+3^d-1,
  \qquad
  (3^d-3\cdot2^{d-1})\,b<w+3^d-1-3\cdot2^{d-2}
  \label{si:eq:stripd}
\end{equation}
the strip condition in dimension $d$.
The two conditions on $b$ of Theorem~\MT{thm:front} are the strip condition in dimension $d$.
For $d=2$, the strip condition is $5b>w+8$ and $3b<w+5$.
At $w=1$, the strip condition is $1.8<b<2$.

\begin{lemma}[Counting defectors in a box]\label{si:lem:count}
Let $P\subseteq\mathbb{Z}$ be a set with at least two points in every maximal interval.
For $x\in\mathbb{Z}$, let $\zeta_P(x)\coloneqq|\{x-1,x,x+1\}\cap P|$.
For $u\in\mathbb{Z}^{d-1}$, let $\zeta(u)\coloneqq|\Omega(u)\cap P^{d-1}|$.
\begin{enumerate}
\item[(a)] For every $u\in\mathbb{Z}^{d-1}$, $\zeta(u)=\zeta_P(u_1)\,\zeta_P(u_2)\cdots\zeta_P(u_{d-1})$.
\item[(b)] For $x\in P$, $\zeta_P(x)=2$ if $x$ is an end of $P$, and $\zeta_P(x)=3$ otherwise.
\item[(c)] For a corner $u$ of $P^{d-1}$, $\zeta(u)=2^{d-1}$.
For every other point $u\in P^{d-1}$, $\zeta(u)\ge3\cdot2^{d-2}$.
\item[(d)] Let $x\in\mathbb{Z}$.
Suppose $\{x-1,x,x+1\}$ has a point of $P$ and no end of $P$.
Then $\zeta_P(y)=3$ for every $y\in\{x-1,x,x+1\}$.
\end{enumerate}
\end{lemma}

\begin{proof}
(a) The set $\Omega(u)\cap P^{d-1}$ is the product of the sets $\{u_i-1,u_i,u_i+1\}\cap P$ over $1\le i\le d-1$.

(b) Let $x\in P$.
If $x$ is no end of $P$, then $x-1$ and $x+1$ are in $P$.
If $x$ is an end of $P$, then $x-1$ or $x+1$ is outside $P$.
The maximal interval of $P$ with the point $x$ has a second point next to $x$.
Hence exactly one of $x\pm1$ is in $P$.

(c) By (a) and (b), $\zeta(u)=2^{d-1}$ for a corner $u$.
A point $u\in P^{d-1}$ other than a corner has a coordinate $u_i\notin\partial P$.
By (b), $\zeta_P(u_i)=3$ and $\zeta_P(u_j)\ge2$ for every $j\ne i$.
By (a), $\zeta(u)\ge3\cdot2^{d-2}$.

(d) Let $\omega\coloneqq\{x-1,x,x+1\}$.
Suppose $\omega$ has a point outside $P$.
The set $\omega$ also has a point of $P$.
Hence two consecutive points of $\omega$ are a point of $P$ and a point outside $P$.
The point of $P$ in the pair is an end of $P$ in $\omega$, against the assumption.
Hence $\omega\subseteq P$.
Every point of $\omega$ is in $P$ and is no end of $P$.
By (b), $\zeta_P(y)=3$ for every $y\in\omega$.
\end{proof}

\begin{lemma}[Payoffs next to two equal outer levels]\label{si:lem:payoffs}
Let $P\subseteq\mathbb{Z}$ be a set with at least two points in every maximal interval.
Let $\zeta$ be the function of Lemma~\ref{si:lem:count}.
Let $s$ be a state.
Suppose every individual with $h>t$ is a cooperator in $s$.
Suppose also each of the levels $t$ and $t-1$ of $s$ equals $P^{d-1}$.
\begin{enumerate}
\item[(a)] Every cooperator payoff is at most $w+3^d-1$.
\item[(b)] For $u\in\mathbb{Z}^{d-1}$, the cooperator at $(u,t+1)$ has the payoff $w+3^d-1-\zeta(u)$.
The cooperator at $(u,t+2)$ has the payoff $w+3^d-1$.
\item[(c)] For $u\in P^{d-1}$, the defector at $(u,t)$ has the payoff $b\,(3^d-2\zeta(u))$.
\item[(d)] For $u\in P^{d-1}$, the defector at $(u,t-1)$ has a payoff of at most $b\,(3^d-2\zeta(u))$.
\end{enumerate}
\end{lemma}

\begin{proof}
(a) Every individual has $3^d-1$ neighbors.

(b) The cooperator at $(u,t+1)$ has $3^{d-1}$ cooperating neighbors in level $t+2$.
The cooperator has $3^{d-1}-1$ cooperating neighbors in level $t+1$ and $3^{d-1}-\zeta(u)$ in level $t$.
Every neighbor of the cooperator at $(u,t+2)$ is in a level above $t$ and is a cooperator.

(c) The defector at $(u,t)$ has $3^{d-1}$ cooperating neighbors in level $t+1$.
The defector has $3^{d-1}-\zeta(u)$ cooperating neighbors in level $t$.
The defector also has $3^{d-1}-\zeta(u)$ cooperating neighbors in level $t-1$, because level $t-1$ equals level
$t$.

(d) The defector at $(u,t-1)$ has $3^{d-1}-\zeta(u)$ cooperating neighbors in each of the levels $t$ and $t-1$.
The defector has at most $3^{d-1}$ cooperating neighbors in level $t-2$.
\end{proof}

\begin{lemma}[The next two outer levels are determined by two equal outer levels]\label{si:lem:twolevel}
Assume the strip condition in dimension $d$.
Let $s$ be a state without ties.
Let $P\subseteq\mathbb{Z}$ be a set with at least two points in every maximal interval.
Suppose every individual with $h>t$ is a cooperator in $s$.
Suppose also each of the levels $t$ and $t-1$ of $s$ equals $P^{d-1}$.
Then every individual with $h>t+1$ is a cooperator in $M(s)$.
Each of the levels $t+1$ and $t$ of $M(s)$ equals $L(P)^{d-1}$.
\end{lemma}

\begin{proof}
We use two consequences of Lemmas~\ref{si:lem:count} and~\ref{si:lem:payoffs}.
\begin{enumerate}
\item[(1)] Let $e$ be a corner of $P^{d-1}$.
By Lemma~\ref{si:lem:payoffs}(c) and Lemma~\ref{si:lem:count}(c), the defector at $(e,t)$ earns
$b\,(3^d-2^d)$.
By the first inequality of the strip condition and Lemma~\ref{si:lem:payoffs}(a), the defector at $(e,t)$ earns
more than every cooperator.
\item[(2)] Let $v\in P^{d-1}$ be no corner.
By Lemma~\ref{si:lem:payoffs}(c,~d) and Lemma~\ref{si:lem:count}(c), each of the defectors at $(v,t)$ and
$(v,t-1)$ earns at most $b\,(3^d-3\cdot2^{d-1})$.
\end{enumerate}
Fix $u\in\mathbb{Z}^{d-1}$ and let $z$ be $(u,t+1)$ or $(u,t)$.
The closed neighborhood $\Nb[z]$ has the points $(v,t+1)$ and $(v,t)$ for every $v\in\Omega(u)$.
Every defector in $\Nb[z]$ is at a point $(v,t)$ or $(v,t-1)$ with $v\in\Omega(u)\cap P^{d-1}$, because the levels
above $t$ have no defectors.

Case 1 is the case $u\in L(P)^{d-1}$.
For every $i$, there is an end $e_i$ of $P$ with $|u_i-e_i|\le1$.
The corner $e\coloneqq(e_1,\dots,e_{d-1})$ is in $\Omega(u)$.
The defector at $(e,t)$ is in $\Nb[z]$.
By (1), the defector at $(e,t)$ earns more than every cooperator.
The individual $z$ therefore becomes a defector.

Case 2 is the case $u\notin L(P)^{d-1}$.
Some coordinate $u_i$ has no end of $P$ at distance at most $1$.
Hence no point of $\Omega(u)$ is a corner of $P^{d-1}$.

Case 2a is the case $z=(u,t+1)$.
By Lemma~\ref{si:lem:payoffs}(b), the cooperator at $(u,t+2)\in\Nb[z]$ earns $w+3^d-1$.
By (2), every defector in $\Nb[z]$ earns at most $b\,(3^d-3\cdot2^{d-1})$.
By the second inequality of the strip condition, $b\,(3^d-3\cdot2^{d-1})<w+3^d-1$.
Hence $z$ becomes a cooperator.

Case 2b is the case $z=(u,t)$ and $\Omega(u)\cap P^{d-1}=\emptyset$.
Then $\Nb[z]$ has no defector.
Hence $z$ becomes a cooperator.

Case 2c is the case $z=(u,t)$ and $\Omega(u)\cap P^{d-1}\ne\emptyset$.
Let $v^*$ be a point of $\Omega(u)\cap P^{d-1}$ with the smallest value of $\zeta$.
The set $\{u_i-1,u_i,u_i+1\}$ has a point of $P$ and no end of $P$.
By Lemma~\ref{si:lem:count}(d), $\zeta_P(v^*_i)=3$.
By Lemma~\ref{si:lem:count}(b), $\zeta_P(v^*_j)\ge2$ for every $j$.
By Lemma~\ref{si:lem:count}(a), $\zeta(v^*)\ge3\cdot2^{d-2}$.
By Lemma~\ref{si:lem:payoffs}(c,~d) and the choice of $v^*$, every defector in $\Nb[z]$ earns at most
$b\,(3^d-2\zeta(v^*))$.
By Lemma~\ref{si:lem:payoffs}(b), the cooperator at $(v^*,t+1)\in\Nb[z]$ earns $w+3^d-1-\zeta(v^*)$.
The difference of the two payoffs is
\[
  w+3^d-1-\zeta(v^*)-b\,\bigl(3^d-2\zeta(v^*)\bigr)=w+3^d-1-3^d\,b+(2b-1)\,\zeta(v^*).
\]
By the first inequality of the strip condition, $b>1$.
The difference therefore increases with $\zeta(v^*)$.
At $\zeta(v^*)=3\cdot2^{d-2}$, the difference is positive by the second inequality of the strip condition.
The cooperator at $(v^*,t+1)$ therefore earns more than every defector in $\Nb[z]$.
The individual $z$ becomes a cooperator.

Hence each of the levels $t+1$ and $t$ of $M(s)$ equals $L(P)^{d-1}$.
For an individual $z$ with $h\ge t+2$, every individual of $\Nb[z]$ is a cooperator in $s$.
The individual $z$ therefore remains a cooperator.
\end{proof}

Lemma~\ref{si:lem:twolevel} has no hypothesis on the levels $h\le t-2$.
The lemma is the shielding property of the main text.

\begin{proof}[Proof of Theorem~\MT{thm:front}]
By hypothesis, every state is without ties.
We prove a statement $Q(t)$ with two parts by induction on $t\ge1$.
All individuals with $h>t$ are cooperators in generation $t$.
Each of the levels $t$ and $t-1$ of generation $t$ equals $P_t^{d-1}$.

For $t=1$, the defector at the origin earns $b\,(3^d-1)$ in generation $0$.
By the first inequality of the strip condition, $b\,(3^d-1)>b\,(3^d-2^d)>w+3^d-1$.
Every cooperator earns at most $w+3^d-1$.
The individuals $z$ with the origin in $\Nb[z]$ therefore become defectors.
All other individuals remain cooperators.
The set of defectors of generation $1$ is therefore the cube $[-1,1]^d$.
Each of the levels $1$ and $0$ equals $[-1,1]^{d-1}=P_1^{d-1}$.

Suppose $Q(t)$ holds.
Every maximal interval of $P_t$ has at least three points.
The hypotheses of Lemma~\ref{si:lem:twolevel} therefore hold with $P=P_t$.
By Lemma~\ref{si:lem:twolevel}, each of the levels $t+1$ and $t$ of generation $t+1$ equals $L(P_t)^{d-1}$.
By Lemma~\ref{si:lem:block}, $L(P_t)^{d-1}=P_{t+1}^{d-1}$.
All individuals with $h>t+1$ are cooperators in generation $t+1$.
Hence $Q(t+1)$ holds.
\end{proof}

The update map is equivariant under every symmetry of $\mathbb{Z}^d$ (Lemma~\ref{si:lem:equiv}).
The initial state is invariant under every permutation of the coordinates and every change of sign of a
coordinate.
The statement of Theorem~\MT{thm:front} therefore holds on each of the $2d$ faces of the cube $[-t,t]^d$.
For $w=1$ and $1.8<b<2$ on $\mathbb{Z}^2$, every state is without ties by Lemma~\ref{si:lem:noties}.
The hypothesis on ties of Theorem~\MT{thm:front} therefore holds for the original model.

\begin{proposition}[The strip condition in dimension $d$ is sharp]\label{si:prop:sharpd}
Let $d\ge2$ and $w>0$.
Let $(w,b)$ be on no comparison line of $\mathbb{Z}^d$.
\begin{enumerate}
\item[(i)] If $(3^d-2^d)\,b<w+3^d-1$, then the statement of Theorem~\MT{thm:front} is false at a generation
$t\le2$.
\item[(ii)] If $(3^d-2^d)\,b>w+3^d-1$ and $(3^d-3\cdot2^{d-1})\,b>w+3^d-1-3\cdot2^{d-2}$, then the statement of
Theorem~\MT{thm:front} holds for $t\le2$ and is false at $t=3$.
\end{enumerate}
\end{proposition}

\begin{proof}
(i) If the statement is false at $t=1$, then (i) holds.
Suppose the statement holds at $t=1$.
In generation $1$, each of the levels $1$ and $0$ equals $[-1,1]^{d-1}$.
The levels above level $1$ have no defectors.
We apply Lemma~\ref{si:lem:payoffs} with $t=1$ and $P=[-1,1]$.
Let $u\in\mathbb{Z}^{d-1}$ and $z\coloneqq(u,2)$.
By Lemma~\ref{si:lem:payoffs}(b), the cooperator at $(u,3)\in\Nb[z]$ earns $w+3^d-1$.
Every defector in $\Nb[z]$ is at a point $(v,1)$ with $v\in[-1,1]^{d-1}$.
For every $v\in[-1,1]^{d-1}$, $\zeta(v)\ge2^{d-1}$ by Lemma~\ref{si:lem:count}(c).
By Lemma~\ref{si:lem:payoffs}(c), every defector in $\Nb[z]$ earns at most $b\,(3^d-2^d)<w+3^d-1$.
Hence $z$ becomes a cooperator.
Level $2$ of generation $2$ therefore has no defector.
The set $P_2^{d-1}=[-2,2]^{d-1}$ is not empty.
The statement is therefore false at $t=2$.

(ii) In the proof of Theorem~\MT{thm:front} for $t=1$, we use only the first inequality of the strip condition.
We follow the proof of Lemma~\ref{si:lem:twolevel} with $t=1$ and $P=[-1,1]$.
Then $L(P)=[-2,2]$.
Every point $u\notin[-2,2]^{d-1}$ has a coordinate with $|u_i|\ge3$.
Hence $\Omega(u)\cap[-1,1]^{d-1}=\emptyset$ for every $u\notin[-2,2]^{d-1}$.
Case 2 of the proof is Case 2b for every $u\notin[-2,2]^{d-1}$.
In Case 1 and Case 2b, we use only the first inequality of the strip condition.
Hence each of the levels $2$ and $1$ of generation $2$ equals $[-2,2]^{d-1}=P_2^{d-1}$.
The levels above level $2$ have no defectors.

Let $u^\circ\in\mathbb{Z}^{d-1}$ be the point with first coordinate $0$ and all other coordinates $1$.
Let $z\coloneqq(u^\circ,2)$.
The box $\Omega(u^\circ)$ is a subset of $[-2,2]^{d-1}$.
Hence every individual of $\Nb[z]$ in the levels $1$ and $2$ is a defector in generation $2$.
The cooperators of $\Nb[z]$ are the individuals $(v,3)$ with $v\in\Omega(u^\circ)$.
We apply Lemma~\ref{si:lem:payoffs} with $t=2$ and $P=[-2,2]$.
For $y\in\{-1,0,1\}$, $\zeta_P(y)=3$.
For $y\in\{0,1,2\}$, $\zeta_P(y)\ge2$.
By Lemma~\ref{si:lem:count}(a), $\zeta(v)\ge3\cdot2^{d-2}$ for every $v\in\Omega(u^\circ)$.
By Lemma~\ref{si:lem:payoffs}(b), every cooperator of $\Nb[z]$ earns at most $w+3^d-1-3\cdot2^{d-2}$.
Let $v^\circ\in\Omega(u^\circ)$ be the point with first coordinate $0$ and all other coordinates $2$.
Then $\zeta(v^\circ)=3\cdot2^{d-2}$.
By Lemma~\ref{si:lem:payoffs}(c), the defector at $(v^\circ,2)$ earns $b\,(3^d-3\cdot2^{d-1})$.
By the assumption of (ii), the defector at $(v^\circ,2)$ earns more than every cooperator of $\Nb[z]$.
The individual $z$ is therefore a defector in generation $3$.
The point $0$ is not in $P_3=\{-3,-2,-1,1,2,3\}$.
Hence $u^\circ\notin P_3^{d-1}$ and $s_3(u^\circ,2)=D$.
The statement of Theorem~\MT{thm:front} is therefore false at $t=3$.
\end{proof}

Each endpoint of the interval of the strip condition in dimension $d$ is a comparison value.
By Theorem~\MT{thm:front} and Proposition~\ref{si:prop:sharpd}, the statement of Theorem~\MT{thm:front} holds for
every $t\ge1$ if and only if the strip condition in dimension $d$ holds.

\begin{corollary}[An interval of $b$ exists exactly for large weights]\label{si:cor:weights}
Let $d\ge2$ and $w>0$.
The strip condition in dimension $d$ holds for some $b$ if and only if $2w>3^d-3\cdot2^d+2$.
\end{corollary}

\begin{proof}
Let $\lambda\coloneqq w+3^d-1$.
The strip condition holds for some $b$ exactly when
$\lambda\,(3^d-3\cdot2^{d-1})<(\lambda-3\cdot2^{d-2})\,(3^d-2^d)$.
After expansion, the inequality is $2^{d-1}\lambda>3\cdot2^{d-2}\,(3^d-2^d)$.
Equivalently, $2\lambda>3\,(3^d-2^d)$ and $2w>3^d-3\cdot2^d+2$.
\end{proof}

At $w=1$, the strip condition in dimension $d$ holds for no $b$ when $d\ge3$.
\begin{corollary}[The surface of the cube is complete exactly at powers of two]\label{si:cor:surface}
Assume the hypotheses of Theorem~\MT{thm:front}.
For $t\ge1$, every individual on the boundary of $[-t,t]^d$ is a defector in generation $t$ if and only if
$t=2^k$ with $k\ge0$.
\end{corollary}

\begin{proof}
The boundary of $[-t,t]^d$ is the union of $2d$ faces.
By Theorem~\MT{thm:front}, every individual on the face $h=t$ is a defector exactly when
$[-t,t]^{d-1}\subseteq P_t^{d-1}$.
Because $P_t\subseteq[-t,t]$, the inclusion holds exactly when $P_t=[-t,t]$.

We use the centers $c_j=4j-2m$ of the proof of Lemma~\ref{si:lem:block}.
For $t=1$, $P_1=[-1,1]$.
For odd $t=2m+1\ge3$, every center $4j-2m$ is congruent to $-2m$ modulo $4$.
The site $-2m+2$ of $[-t,t]$ is therefore in no block of $P_t$.
For even $t=2m+2$, suppose some $j\in[0,m]$ is not in $S_m$.
Then the site $c_j$ is in no block, because the neighboring blocks are $[c_j-6,c_j-2]$ and $[c_j+2,c_j+6]$.
If $S_m=[0,m]$, then consecutive blocks have one common site.
Hence $P_t=[c_0-2,c_m+2]=[-t,t]$ if $S_m=[0,m]$.
The bits of $m$ are the numbers $m_i\in\{0,1\}$ with $m=\sum_i m_i2^i$.
By Lucas' theorem, $S_m=[0,m]$ exactly when every bit of $m$ is $1$~\cite{lucas1878}.
Equivalently, $m=2^k-1$ and $t=2^{k+1}$.
Hence $P_t=[-t,t]$ exactly when $t=2^k$ with $k\ge0$.
By the symmetry of the cube, the same holds on every face.
\end{proof}

\begin{corollary}[The space-time trace of a face is a self-similar fractal]\label{si:cor:fractal}
Assume the hypotheses of Theorem~\MT{thm:front}.
For $n\ge1$, let
\[
  Y_n\coloneqq\bigl\{(u,t)/2^n:1\le t\le2^n,\ u\in\mathbb{Z}^{d-1},\ s_t((u,t))=D\bigr\}\subseteq\mathbb{R}^d.
\]
As $n\to\infty$, $Y_n$ converges in the Hausdorff metric to a compact set of Hausdorff dimension
$\log(2^{d-1}+1)/\log2$.
\end{corollary}

\begin{proof}
Let $\Psi\subseteq\{0,1\}^d$ be the set of the zero vector and the $2^{d-1}$ vectors $(\eta,1)$ with
$\eta\in\{0,1\}^{d-1}$.
Let $\Xi$ be the set of possible sums $\sum_{l\ge1}2^{-l}\psi_l$ with $\psi_l\in\Psi$ for every $l$.
The set $\Xi$ is the attractor of the $2^{d-1}+1$ functions $x\mapsto(x+\psi)/2$ with
$\psi\in\Psi$~\cite{hutchinson1981}.
The images of the open cube $(0,1)^d$ under these functions are disjoint subsets of $(0,1)^d$.
By the theorem of Moran with the open set condition, $\Xi$ has the Hausdorff dimension
$\log|\Psi|/\log2=\log(2^{d-1}+1)/\log2$~\cite{moran1946,hutchinson1981}.

By Lucas' theorem, $\binom{m}{j}$ is odd exactly when every bit of $j$ is at most the bit of $m$ (when written in binary)
at the same position~\cite{lucas1878}.
Let $\Pi_n$ be the set of the points $(j,m)/2^n$ with $0\le m<2^n$ and $j\in S_m^{d-1}$.
Hence $\Pi_n$ is the set of the sums $\sum_{l=1}^{n}2^{-l}\psi_l$ with $\psi_l\in\Psi$.
The zero vector is in $\Psi$.
Hence $\Pi_n\subseteq\Xi$.
Every point of $\Xi$ is at distance at most $\sqrt d\,2^{-n}$ from $\Pi_n$.
Hence $\Pi_n$ converges to $\Xi$ in the Hausdorff metric.

Let $\Phi((x,y))\coloneqq(2x-y\mathbf{1},y)$ for $x\in\mathbb{R}^{d-1}$ and $y\in\mathbb{R}$, with
$\mathbf{1}\coloneqq(1,\dots,1)$.
The point $\Phi((j,m)/2^{n-1})$ is $(c,2m)/2^n$, with the block centers $c_i\coloneqq2(2j_i-m)$ of
Eq.~(\MT{eq:pascal}).
By Theorem~\MT{thm:front}, the defectors on the face at the generations $t=2m+1$ and $t=2m+2$ are the points of
the blocks of radius at most $2$ around the centers $c$ with $j\in S_m^{d-1}$.
Every generation $t$ with $1\le t\le2^n$ has $m=\lfloor(t-1)/2\rfloor<2^{n-1}$.
Hence every point of $Y_n$ is at distance at most $2\sqrt d\,2^{-n}$ from $\Phi(\Pi_{n-1})$.
Every point $(c,2m)/2^n$ of $\Phi(\Pi_{n-1})$ is at distance $2^{-n}$ from the point $(c,2m+1)/2^n$ of $Y_n$.
Hence $Y_n$ converges to $\Phi(\Xi)$ in the Hausdorff metric.
The map $\Phi$ is linear and invertible.
Hence $\Phi(\Xi)$ has the Hausdorff dimension of $\Xi$.
\end{proof}

The set $\Phi(\Xi)$ is the attractor of the functions $x\mapsto(x+\Phi\psi)/2$ with $\psi\in\Psi$.
The points $\Phi\psi$ are the origin and the $2^{d-1}$ points $(\pm1,\dots,\pm1,1)$.
For $d=2$, the set $\Phi(\Xi)$ is the Sierpi\'nski triangle with the vertices $(0,0)$, $(-1,1)$, and $(1,1)$.

At $w=1$ and $d\ge3$, the hypotheses of Theorem~\MT{thm:front} hold for no $b$ (Corollary~\ref{si:cor:weights}).
We computed the trajectory from one defector at the origin in integer arithmetic at $w=1$.
On $\mathbb{Z}^3$, we took $1.5883<b<1.6$ and $t\le128$.
On $\mathbb{Z}^4$, we took $1.3065<b<1.\overline{307692}$ and $t\le129$.
Each interval of $b$ lies between two consecutive comparison values.
The trajectory is therefore the same for every $b$ in the interval.
In each computation, $s_t((u,t))=D$ exactly when $u\in P_t^{d-1}$.
Level $t-1$ has more defectors than level $t$ at every odd $t$ with $3\le t\le19$ on $\mathbb{Z}^3$ and with
$3\le t\le9$ on $\mathbb{Z}^4$.
Figure~\ref{si:fig:fractals} displays the fronts on the cube and on the hypercube.

At $w=1$, we also computed the trajectory from one defector for $t\le256$ on two plane graphs.
The graphs are the tiling by squares and octagons with tiles sharing an edge as neighbors, for $1.8<b<2$ and
$2.25<b<3$, and the triangular lattice with the $12$ nearest vertices as neighbors, for $2.1\overline{6}<b<2.6$.
The front of generation $t$ is the set of defectors at graph distance $t$ from the initial defector.
On each graph, for every $b$ of the stated ranges other than a comparison value, for $1\le u\le2^k$, and for
$2^k+u\le256$, the front of generation $2^k+u$ is the part at graph distance
$2^k+u$ of the union of the translates of the front of generation $u$ by the vectors from the initial defector to the
individuals at graph distance $2^k$ with the largest Euclidean distance from the initial defector.

\section{On symmetric states, the game is the chamber game}
\label{si:orbits}\label{si:wedge}

A symmetry of $G$ is a bijection $\phi:V\to V$ with $y\in \Nb(x)$ exactly when $\phi y\in \Nb(\phi x)$.
The image of a state $s$ under $\phi$ is the state $\phi s$ with $(\phi s)(x)\coloneqq s(\phi^{-1}x)$.

\begin{lemma}[The update map is equivariant under every symmetry]\label{si:lem:equiv}
Let $\phi$ be a symmetry of $G$ and $s$ a state without ties.
Then $\phi s$ is without ties and $M(\phi s)=\phi(M(s))$.
\end{lemma}

\begin{proof}
The image of $\Nb(x)$ under the symmetry $\phi$ is $\Nb(\phi x)$.
By the definition of the image state, $(\phi s)(\phi y)=s(y)$.
Hence $k_{\phi s}(\phi x)=k_s(x)$ and $\pi_{\phi s}(\phi x)=\pi_s(x)$.
The multiset of pairs (strategy, payoff) over $\Nb[\phi x]$ in state $\phi s$ equals the multiset over $\Nb[x]$ in state
$s$.
Without ties, the new strategy of an individual is a function of the multiset over the closed neighborhood.
\end{proof}

Let $\Lambda$ be a group of symmetries of $G$.
For orbits $O$ and $O'$ of $\Lambda$ and an individual $x\in O$, let $W(O,O')\coloneqq|\Nb(x)\cap O'|$.
The number $W(O,O')$ is the same for every $x\in O$.
For a symmetry $\phi\in\Lambda$ with $x'=\phi x$, the image of $\Nb(x)\cap O'$ under $\phi$ is $\Nb(x')\cap O'$.
The individuals of the orbit game are the orbits of $\Lambda$.
Let $\bar k(O)$ be the sum of $W(O,O')$ over the cooperating orbits $O'$.
A cooperating orbit $O$ earns $w+\bar k(O)$.
A defecting orbit $O$ earns $b\,\bar k(O)$.
Each orbit $O$ adopts the strategy of the highest earner among $O$ and the orbits $O'$ with $W(O,O')>0$.
The orbit game has the update map $\bar M$.
A state $s$ is $\Lambda$-symmetric if $\phi s=s$ for every $\phi\in\Lambda$.
The orbit state of a $\Lambda$-symmetric state $s$ is $\bar s(\Lambda x)\coloneqq s(x)$.

\begin{proposition}[On symmetric states, the game is the orbit game]\label{si:prop:orbits}
Let $\Lambda$ be a group of symmetries of $G$.
Let $s$ be a $\Lambda$-symmetric state without ties.
Then $M(s)$ is $\Lambda$-symmetric with $\overline{M(s)}=\bar M(\bar s)$.
\end{proposition}

\begin{proof}
By Lemma~\ref{si:lem:equiv}, $\phi(M(s))=M(\phi s)=M(s)$ for every $\phi\in\Lambda$.
Hence $M(s)$ is $\Lambda$-symmetric.
For $x\in O$, the number of cooperating neighbors is $k_s(x)=\sum_{O'}W(O,O')[\bar s(O')=C]=\bar k(O)$.
Hence the payoff of $x$ in $G$ equals the payoff of $O$ in the orbit game.
The orbits of the individuals of $\Nb[x]$ are $O$ and the orbits $O'$ with $W(O,O')>0$.
Each individual of $\Nb[x]$ has the strategy and the payoff of the orbit of the individual.
The highest payoff in $\Nb[x]$ and the strategies with the highest payoff are therefore the same in $G$ and in the
orbit game.
Hence $(M(s))(x)=(\bar M\bar s)(O)$.
\end{proof}

Let $\Gamma$ be a finite Coxeter group generated by reflections in mirrors of $G$, with a chamber $\mathcal{C}$.

\begin{lemma}[One chamber has one individual of every orbit]\label{si:lem:chamber}
For every orbit $O$ of $\Gamma$, $|O\cap\mathcal{C}|=1$.
\end{lemma}

\begin{proof}
By the chamber theorem, every point of $\mathbb{R}^d$ has exactly one image under $\Gamma$ in the chamber
$\mathcal{C}$~\cite[Sec.~1.12]{humphreys1990}.
Every element of $\Gamma$ is a symmetry of $G$.
The image of the position of an individual is therefore the position of an individual.
Distinct individuals sit at distinct points.
\end{proof}

For an individual $z$, the individual $\rho(z)$ is the individual of $\mathcal{C}$ in the orbit of $z$.

\begin{proof}[Proof of Proposition~\MT{thm:game}]
By Proposition~\ref{si:prop:orbits} with $\Lambda=\Gamma$, the state $s_{t+1}=M(s_t)$ is $\Gamma$-symmetric.
By Lemma~\ref{si:lem:chamber}, the map $x\mapsto\Gamma x$ is a bijection from the individuals of $\mathcal{C}$ onto
the orbits of $\Gamma$.
The image of the orbit of an individual $z$ under the inverse map is the individual $\rho(z)$.
Let $x\in\mathcal{C}$ have the neighbors $z_1,\dots,z_k$ in $G$.
For an orbit $O'$, the weight $W(\Gamma x,O')$ is the number of indices $i$ with $\rho(z_i)\in O'$.
The opponents of $x$ in the chamber game are therefore the neighbors of the orbit $\Gamma x$ in the orbit game, with
the same multiplicities.
The chamber game is therefore the orbit game, with each orbit named by the individual of the orbit in $\mathcal{C}$.
Hence $s_{t+1}|_{\mathcal{C}}=M_{\mathcal{C}}(s_t|_{\mathcal{C}})$.
\end{proof}

Let $\sigma\in\Gamma$ be the reflection in the mirror of one wall of $\mathcal{C}$.
Let $z$ be an individual in the chamber $\sigma\mathcal{C}$.
Then $\rho(z)=\sigma z$, because $\sigma z$ is in the orbit of $z$ and in $\sigma\sigma\mathcal{C}=\mathcal{C}$.
Each mirror of a wall of $\mathcal{C}$ is therefore a reflecting wall.

In the Poincar\'e disc, every hyperbolic isometry with the center as a fixed point is a Euclidean rotation or
reflection about the center~\cite{beardon1983}.
The wedge between two mirrors at the angle $\pi/p$ is therefore a chamber of $I_2(p)$ on the hyperbolic disc.
The elements of the group $A_{n-1}$ are the permutations of the coordinates of $\mathbb{R}^n$.
The groups $B_n$ and $D_n$ also have the sign changes and the even numbers of sign changes of the coordinates as
elements.
Chambers of the three groups are the sets of points with $x_1\le x_2\le\dots\le x_n$, with
$0\le x_1\le x_2\le\dots\le x_n$, and with $|x_1|\le x_2\le\dots\le x_n$~\cite{humphreys1990}.

On the $n\times n$ board with $n=2m+1$, the closed wedge between the mirrors $y=0$ and $y=x$ is the triangle
$0\le y\le x\le m$.
The wedge has $\sum_{x=0}^{m}(x+1)=(m+1)(m+2)/2=(n+1)(n+3)/8$ individuals.

\begin{figure}[p]
\setlength{\abovecaptionskip}{3pt}
\centering
\includegraphics[width=496.8pt]{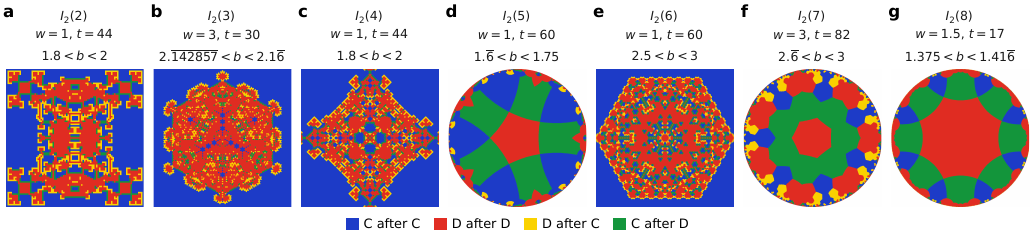}
\caption{Kaleidoscopes with the groups $I_2(2)$ to $I_2(8)$.
Each panel displays the strategies in generations $t-1$ and $t$.
(a)~Two neighboring individuals of the square lattice with eight neighbors are the initial defectors.
(b)~The individuals at the three corners of one triangle of the triangular lattice with twelve neighbors are the
initial defectors.
(c)~The individuals are the squares and the octagons of a plane tiling ($N=30{,}445$).
(d,~f,~g)~The individuals are the tiles of a hyperbolic disc with four pentagons, three heptagons, and four
octagons at every vertex ($N=10{,}651$, $11{,}173$, and $17{,}441$).
The central tile is the initial defector in panels c, d, f, and g.
Neighbors are tiles with a common edge, or with a common vertex in panel d.
(e)~The individuals are the vertices of a plane tiling with two triangles and two hexagons at every vertex
($N=30{,}648$).
The six vertices of the central hexagon are the initial defectors.}
\label{si:fig:gallery}

\smallskip
\begin{minipage}[t]{0.69\textwidth}
\centering
\includegraphics[width=\textwidth]{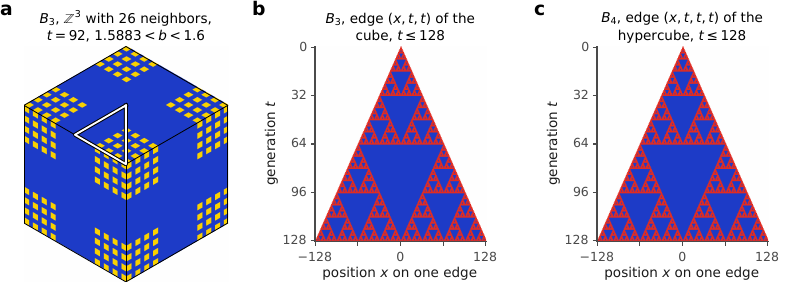}
\caption{The expanding front in three and four dimensions ($w=1$).
(a)~The cube $[-t,t]^3$ is displayed in the colors of Fig.~\ref{si:fig:gallery}.
The white triangle is the part of one chamber on the top face.
(b,~c)~Defectors are displayed in red and cooperators in blue.
Each edge equals the expanding front $P_t$ for $t\le128$.
The hypercube is $[-t,t]^4$ on $\mathbb{Z}^4$ with $80$ neighbors ($1.3065<b<1.\overline{307692}$).
Panel c is drawn from $P_t$.}
\label{si:fig:fractals}
\end{minipage}\hfill
\begin{minipage}[t]{0.30\textwidth}
\centering
\includegraphics[width=0.9333\textwidth]{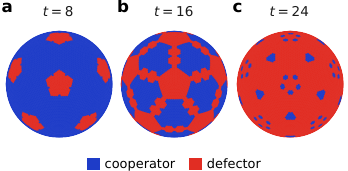}
\caption{The group $H_3$ on the icosahedron with each face divided into $32^2$ triangles ($N=10{,}242$, $w=1$,
$2.\overline{3}<b<2.5$).
The group $H_3$ is the symmetry group of the icosahedron.
The individuals are the vertices, with the ends of an edge as neighbors.
The view is along an axis through one vertex.
The $12$ vertices of the icosahedron are the initial defectors.
The state has period six from generation $23$.}
\label{si:fig:sphere}
\end{minipage}

\smallskip
\includegraphics[width=504pt]{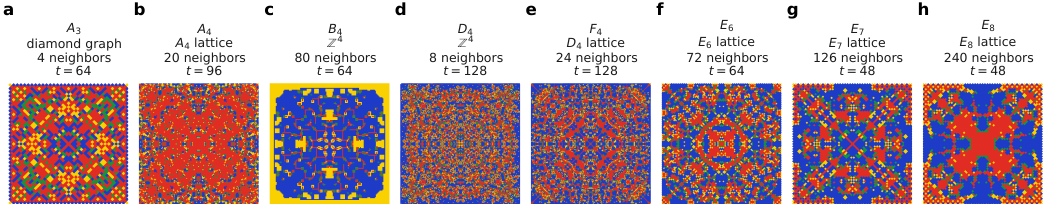}
\caption{Kaleidoscopes of eight Coxeter groups on a plane through the origin ($w=1$).
Each panel displays the individuals on the plane of two orthogonal vectors of equal length from the origin to
individuals, in generations $t-1$ and $t$.
(a)~The individuals are the points of $\mathbb{Z}^3$ with even coordinates and a coordinate sum divisible by four,
together with the same points shifted by $(1,1,1)$.
Neighbors differ by $\pm1$ in every coordinate.
(b,~e~to~h)~The individuals are the points of the root lattices $A_4$, $D_4$, $E_6$, $E_7$, and $E_8$, with the
nearest points as neighbors~\cite{conway1999}.
The initial defectors are the eight points $(\pm1,\pm1,\pm1,\pm1)$ with an even number of coordinates $-1$ in
panel d and the individual at the origin in the other panels.
The intervals of $b$ between two consecutive comparison values in panels a to h are $1.\overline{6}<b<2$, $1.625<b<1.\overline{63}$,
$1.3065<b<1.\overline{307692}$, $1.\overline{285714}<b<1.\overline{3}$, $1.\overline{714285}<b<1.\overline{72}$,
$1.\overline{432}<b<1.4\overline{3}$, $1.3958\overline{3}<b<1.3962$, and $1.40861<b<1.40869$, respectively.
The colors are the colors of Fig.~\ref{si:fig:gallery}.}
\label{si:fig:planes}
\end{figure}

Figures~\ref{si:fig:gallery}, \ref{si:fig:sphere}, and~\ref{si:fig:planes} display kaleidoscopes of finite
Coxeter groups on other graphs.

\section{Kaleidoscopes with stochasticity}
\label{si:noise}

Let $\beta>0$ and let $s$ be a state with finitely many defectors.
In the stochastic rule, the individuals choose independently.
Individual $x$ chooses $y\in\Nb[x]$ with probability $e^{\beta\pi_s(y)}/\sum_{z\in\Nb[x]}e^{\beta\pi_s(z)}$ and
adopts the strategy $s(y)$.
Individual $x$ adopts the strategy $\chi\in\{C,D\}$ with probability $q_s(x,\chi)$.
If $\Nb[x]$ has only cooperators, then $q_s(x,C)=1$.
The probability of the next state $s'$ is the product $K(s,s')\coloneqq\prod_{x}q_s(x,s'(x))$, with finitely
many factors other than $1$.
A $\Gamma$-symmetric state is constant on every orbit.
In an orbit $O$, the smallest number of changes of strategy with a constant result is
$\min\{\kappa_O(s),|O|-\kappa_O(s)\}$.
The asymmetry of Eq.~(\MT{eq:asym}) is therefore the smallest fraction of the individuals of $R_t$ who must change
strategy to reach a $\Gamma$-symmetric state.

\begin{lemma}[The choice probabilities are invariant under every symmetry]\label{si:lem:noiseequiv}
Let $\phi$ be a symmetry of $G$.
Then $q_{\phi s}(\phi x,\chi)=q_s(x,\chi)$ and $K(\phi s,\phi s')=K(s,s')$.
\end{lemma}

\begin{proof}
By the proof of Lemma~\ref{si:lem:equiv}, the image of $\Nb[x]$ under $\phi$ is $\Nb[\phi x]$, with
$(\phi s)(\phi y)=s(y)$ and $\pi_{\phi s}(\phi y)=\pi_s(y)$.
Hence $\phi x$ in state $\phi s$ has the choice probabilities of $x$ in state $s$.
The factor of $K(\phi s,\phi s')$ at $\phi x$ is $q_{\phi s}(\phi x,s'(x))=q_s(x,s'(x))$.
\end{proof}

\begin{proposition}[With stochasticity, the distribution of the state is $\Gamma$-symmetric]\label{si:prop:dist}
Let $s_0$ be $\Gamma$-symmetric.
For every $\beta>0$, every $t\ge0$, every state $s$, and every $\phi\in\Gamma$,
$\Pr[s^\beta_t=\phi s]=\Pr[s^\beta_t=s]$.
\end{proposition}

\begin{proof}
We use induction on $t$.
For $t=0$, $\phi s=s_0$ exactly when $s=s_0$, because $\phi s_0=s_0$.
The map $s\mapsto\phi s$ is a bijection of the states.
By the induction hypothesis and Lemma~\ref{si:lem:noiseequiv},
$\Pr[s^\beta_{t+1}=\phi s']=\sum_{s}\Pr[s^\beta_t=\phi s]\,K(\phi s,\phi s')
=\sum_s\Pr[s^\beta_t=s]\,K(s,s')=\Pr[s^\beta_{t+1}=s']$.
\end{proof}

A trajectory is one sequence of states $s^\beta_0,s^\beta_1,s^\beta_2,\dots$ of the stochastic rule.
Individual $x$ deviates in generation $\tau\ge1$ of a trajectory if $x$ adopts a strategy
$s^\beta_\tau(x)\ne(M(s^\beta_{\tau-1}))(x)$.

\begin{lemma}[An individual deviates with a probability of at most $\Delta e^{-\beta\delta}$]\label{si:lem:deviation}
Let $w>0$ and let $(w,b)$ be on no comparison line.
Then the smallest value $\delta$ of $|w+i-bj|$ over the integers $0\le i\le\Delta$ and $0\le j\le\Delta$ is positive.
In every state $s$, every individual $x$ adopts the strategy other than $(M(s))(x)$ with probability at most
$\Delta e^{-\beta\delta}$.
\end{lemma}

\begin{proof}
Let $\bar\chi$ be the strategy other than $(M(s))(x)$.
If no individual of $\Nb[x]$ has the strategy $\bar\chi$, then $q_s(x,\bar\chi)=0$.
Otherwise let $h$ be the highest payoff in $\Nb[x]$ and $h'$ the highest payoff of an individual of $\Nb[x]$ with
the strategy $\bar\chi$.
One of $h$ and $h'$ is a cooperator payoff $w+i$ and the other is a defector payoff $bj$.
Hence $h-h'\ge\delta$.
At most $\Delta$ individuals of $\Nb[x]$ have the strategy $\bar\chi$.
Hence $q_s(x,\bar\chi)\le\Delta e^{\beta h'}/e^{\beta h}\le\Delta e^{-\beta\delta}$.
\end{proof}

\begin{proof}[Proof of Theorem~\MT{thm:det}]
Let $s_0,s_1,s_2,\dots$ be the deterministic trajectory and let $J_t\coloneqq\{x:s^\beta_t(x)\ne s_t(x)\}$.
For $u\ge0$, let $\hat q_u(x)$ be the probability $q_{s_u}(x,\chi)$ of the strategy $\chi$ other than $s_{u+1}(x)$.
Then $\mu_u=\sum_x\hat q_u(x)$.
The payoff of an individual $y\in\Nb[x]$ is a function of the strategies in $\Nb[y]$.
The strategy $(M(s))(x)$ and the choice probabilities of $x$ are therefore functions of the strategies at distance
at most $2$ from $x$.
A deviation of $x$ in generation $\tau$ is primary if $s^\beta_{\tau-1}$ equals $s_{\tau-1}$ at every individual at
distance at most $2$ from $x$.
Let $x\in J_t$.
If $s^\beta_{t-1}$ equals $s_{t-1}$ at distance at most $2$ from $x$, then
$(M(s^\beta_{t-1}))(x)=s_t(x)\ne s^\beta_t(x)$ and $x$ has a primary deviation in generation $t$.
Otherwise an individual of $J_{t-1}$ is at distance at most $2$ from $x$.
By induction on $t$, every individual of $J_t$ is at distance at most $2(t-\tau)$ from an individual with a primary
deviation in a generation $\tau\le t$.
Let $\nu_\tau$ be the number of primary deviations in generation $\tau$.
Hence $|J_t|\le\sum_{\tau=1}^{t}\nu_\tau V(2(t-\tau))$.
Given $s^\beta_{\tau-1}$, individual $x$ has a primary deviation in generation $\tau$ with probability $0$ or
$\hat q_{\tau-1}(x)$.
Hence $\langle\nu_\tau\rangle\le\mu_{\tau-1}$ and
$\langle|J_t|\rangle\le\sum_{u=0}^{t-1}\mu_uV(2(t-1-u))$.
A defector of generation $t$ has a defector of generation $t-1$ in the closed neighborhood.
Every defector of $s^\beta_t$ and of $s_t$ is therefore in $R_t$.
The $\Gamma$-symmetric state $s_t$ equals $s^\beta_t$ outside $J_t\subseteq R_t$.
Hence $\alpha(s^\beta_t)\le|J_t|/|R_t|$.
\end{proof}

\begin{proof}[Proof of Corollary~\MT{thm:bound}]
An individual with one strategy in the closed neighborhood adopts the one strategy with probability $1$.
Every individual $x$ with $\hat q_u(x)>0$ therefore has a defector of $s_u$ in the closed neighborhood and is in
$R_{u+1}$.
By Lemma~\ref{si:lem:deviation} for the state $s_u$, $\hat q_u(x)\le\Delta e^{-\beta\delta}$.
Hence $\mu_u\le|R_t|\,\Delta e^{-\beta\delta}$ for every $u<t$.
The right side of Theorem~\MT{thm:det} is therefore at most
$\Delta e^{-\beta\delta}\sum_{u=0}^{t-1}V(2(t-1-u))=\Delta e^{-\beta\delta}\sum_{u=0}^{t-1}V(2u)$.
\end{proof}

On the square lattice with eight neighbors, $\Delta=8$, $V(r)=(2r+1)^2$, and
$\sum_{u=0}^{t-1}(4u+1)^2=(16t^3-12t^2-t)/3\le16t^3/3$.
For $w=1$ and $1.8<b<2$, the smallest value is $\delta=\min\{2-b,5b-9\}$.

\section{Lean formalization}
\label{si:lean}

The Lean project \texttt{Kaleidoscopes} is written in Lean~4 (version 4.36.0-rc2) with the Mathlib
library~\cite{demoura2021lean4,mathlib2020} and has no \texttt{sorry} and no added axiom.
In Lean, we checked Theorem~\MT{thm:front}, Lemma~\ref{si:lem:twolevel}, and Corollary~\ref{si:cor:surface} for
$d=2$, Proposition~\MT{thm:game}, Lemmas~\ref{si:lem:noties}, \ref{si:lem:block}, and~\ref{si:lem:equiv}, and
Proposition~\ref{si:prop:orbits}.
We checked Lemma~\ref{si:lem:chamber} for the groups $I_2(p)$, $A_{n-1}$, $B_n$, and $D_n$.
On finite graphs, we checked Lemmas~\ref{si:lem:noiseequiv} and~\ref{si:lem:deviation},
Proposition~\ref{si:prop:dist}, Theorem~\MT{thm:det}, and Corollary~\MT{thm:bound}.
We checked the sharpness of the interval of Theorem~\MT{thm:front} for $d=2$, the agreement of the board with
the lattice for $t\le(n-3)/2$, and the self-similarity $S_{2^k+m}=S_m\cup(S_m+2^k)$ of Pascal's triangle modulo two.
We did not check Theorem~\MT{thm:front}, Lemma~\ref{si:lem:twolevel}, and Corollary~\ref{si:cor:surface} for
$d\ge3$, Lemmas~\ref{si:lem:count} and~\ref{si:lem:payoffs}, Proposition~\ref{si:prop:sharpd},
Corollaries~\ref{si:cor:weights} and~\ref{si:cor:fractal}, the Sierpi\'nski limit, Lemma~\ref{si:lem:chamber} for the other finite Coxeter
groups~\cite{humphreys1990}, Theorem~\MT{thm:det} and Corollary~\MT{thm:bound} on infinite graphs, or the
computations of Sec.~\ref{si:front}.

\bibliography{sources}

\clearpage
\clearpage